\documentclass[aps,superscriptaddress,showpacs,twocolumn,prr]{revtex4-2}

\usepackage{graphicx}
\usepackage{amssymb}
\usepackage{amsmath}
\usepackage{xspace}
\usepackage{color}
\usepackage{bm}
\usepackage{mathtools}
\usepackage{float}

\usepackage{hyperref}
\usepackage{natbib}

\usepackage{placeins}

\usepackage{inconsolata}

\newcommand{\colm}[1]{{\color{blue}#1}}
\newcommand{\colp}[1]{{\color{red}#1}}

\begin{document}

\title{Dynamics of many-body scars in perturbed anyon systems}

\author{Florian Lange}
\affiliation{Erlangen National High Performance Computing Center, Friedrich-Alexander-Universit\"at Erlangen-N\"urnberg, 91058 Erlangen, Germany}
\author{Holger Fehske}
\affiliation{Erlangen National High Performance Computing Center, Friedrich-Alexander-Universit\"at Erlangen-N\"urnberg, 91058 Erlangen, Germany}
\affiliation{Institute of Physics, University of Greifswald, 17489 Greifswald, Germany}

\begin{abstract}
  We investigate the dynamics of perturbed many-body scars in the one-dimensional anyon-Hubbard model with three-body constraint with matrix-product-state methods, including from a quantum-information theory perspective. 
  For small shifts of the wave number from the exact tower of scar states, we observe 
  a slow decay of the amplitude in agreement with the expected long thermalization times of weakly perturbed scars. 
  The speed of the decay is moreover strongly influenced by the statistical parameter $\theta$ of the anyons, with bosons being more stable than pseudo-fermions. 
  We find that local perturbations induced by flipping the order of the scar states spread asymmetrically for anyons and, within the considered intermediate time scales, split into a dispersive part and one that remains localized. 
  Our results can be interpreted in the framework of Fock-space caging. 
\end{abstract}

\maketitle

\section{Introduction}
Quantum many-body scars are atypical states violating the eigenstate thermalization hypothesis in a system that otherwise obeys it~\cite{Moudgalya_2022}. Significant progress has been made in understanding the mechanisms underlying many-body scars using, e.g., embedding approaches~\cite{PhysRevLett.119.030601,PhysRevResearch.1.033144}, 
restricted spectrum generating algebras~\cite{PhysRevB.101.195131,PhysRevB.102.085140} and commutant algebras~\cite{PhysRevX.14.041069}. 
In addition to being relevant for the fundamental topic of thermalization in quantum systems,
many-body scars have been considered for applications in quantum technology because of their 
potential to store quantum information~\cite{Serbyn2021,Chioquetta_2025}. 
Especially in the latter context, it is important how stable the scars are under perturbations. Theoretical studies have indicated a certain robustness, e.g., in the form of a long thermalization time~\cite{PhysRevResearch.2.033044}, but this appears to be highly dependent on both the model and the type of perturbation~\cite{PhysRevB.98.155134,PRXQuantum.4.040348,Chioquetta_2025,2hjm-m1v9,XYZHelicesScars,mqvf-wq91}. 

Many-body scars exist in 
various lattice models, 
including different spin systems~\cite{PhysRevB.98.235155,PhysRevLett.123.147201,Pizzi2025}, 
extended Hubbard models~\cite{PhysRevB.102.075132,PhysRevB.102.085140} and systems with kinetic constraints like the PXP model~\cite{Turner2018,PhysRevB.98.155134}. 
One-dimensional lattice anyons, realized in cold atom experiments with artificial gauge fields~\cite{Keilmann2011,PhysRevLett.115.053002,PhysRevLett.117.205303,PhysRevLett.121.030402,Goerg2019,PhysRevX.10.021031,doi10.1126science.adi3252,dhar2025observing}, have been studied intensely with regard to ground-state phase diagrams~\cite{Keilmann2011,PhysRevLett.115.053002,Tang_2015,PhysRevA.94.013611,PhysRevA.95.063621,PhysRevLett.118.120401,PhysRevLett.126.163201,7n1c-vq2p}, where they effectively interpolate between bosonic and fermionic behavior, and 
transport phenomena~\cite{PhysRevA.86.043631,PhysRevLett.113.050601,PhysRevB.105.205143,PhysRevLett.121.250404,doi10.1126science.adi3252},
but have not received much attention in connection with many-body scars. 
When considering many-body scars as interference effect in Fock-space graphs~\cite{wz33-vczt,benami2025manybodycagesdisorderfreeglassiness,tan2025interferencecagedquantummanybodyscars}, however, such systems are potentially interesting, as the statistical parameter of the anyons introduces hopping phases in the effective single-particle description that can nontrivially change the interference structure. 
To look for scars in these anyon systems, it is natural to start from the related bosonic models, which are smoothly connected to their anyonic counterparts.
For the Bose-Hubbard model, it was shown that staggered dimer states that emerge from unstable periodic orbits in the classical limit exhibit scarred dynamics with long-lived oscillations~\cite{PhysRevLett.130.250402}. Besides these genuine scars, several other many-body scars without reference to a classical limit have been discovered in Bose-Hubbard-type models, including variants with correlated hopping~\cite{Hudomal2020} and the model with a three-body constraint~\cite{PhysRevA.109.L011301}, which features a tower of scars analogous to the bimagnon states in the spin-1 XY chain~\cite{PhysRevLett.123.147201}. 

As recently pointed out~\cite{bonkhoff2026symmetryintegrabilityanyonhubbardmodel}, the latter type of scars also exist in the anyon-Hubbard model with three-body constraint. 
For these exact scar states, the statistical parameter of the anyons essentially acts like a constant Peierls phase and only has the effect of shifting the wave number of the quasiparticles building the tower of states. 
This is no longer true, however, when perturbations are added and the state is not restricted to the scarred subspace. 
In such situations, many-body scars can still affect the dynamics of the system significantly, leading to effects like slow thermalization~\cite{PhysRevResearch.2.033044}, information scrambling with periodic revivals~\cite{PhysRevResearch.4.023095}, and unconventional transport behavior~\cite{821h-8yjz}. 

In this work, we use matrix-product-state (MPS) simulations~\cite{SchollwoeckMPSReview} to numerically study perturbed 
scars in the anyon-Hubbard model 
and elucidate the relevance of the statistical parameter. After introducing the model and the numerical method, we investigate the equilibration dynamics of the state when the wave number of the quasiparticle operator is shifted away from the scar value, which can also be regarded as a global quench of the Hamiltonian. We then analyze the effect of a local perturbation from the perspective of quantum information scrambling via the Holevo information~\cite{Hol73,PhysRevResearch.4.023095}. We conclude with a short summary and discussion of the results.

\begin{figure*}[tb]
  \centering
  \includegraphics[width=1\linewidth]{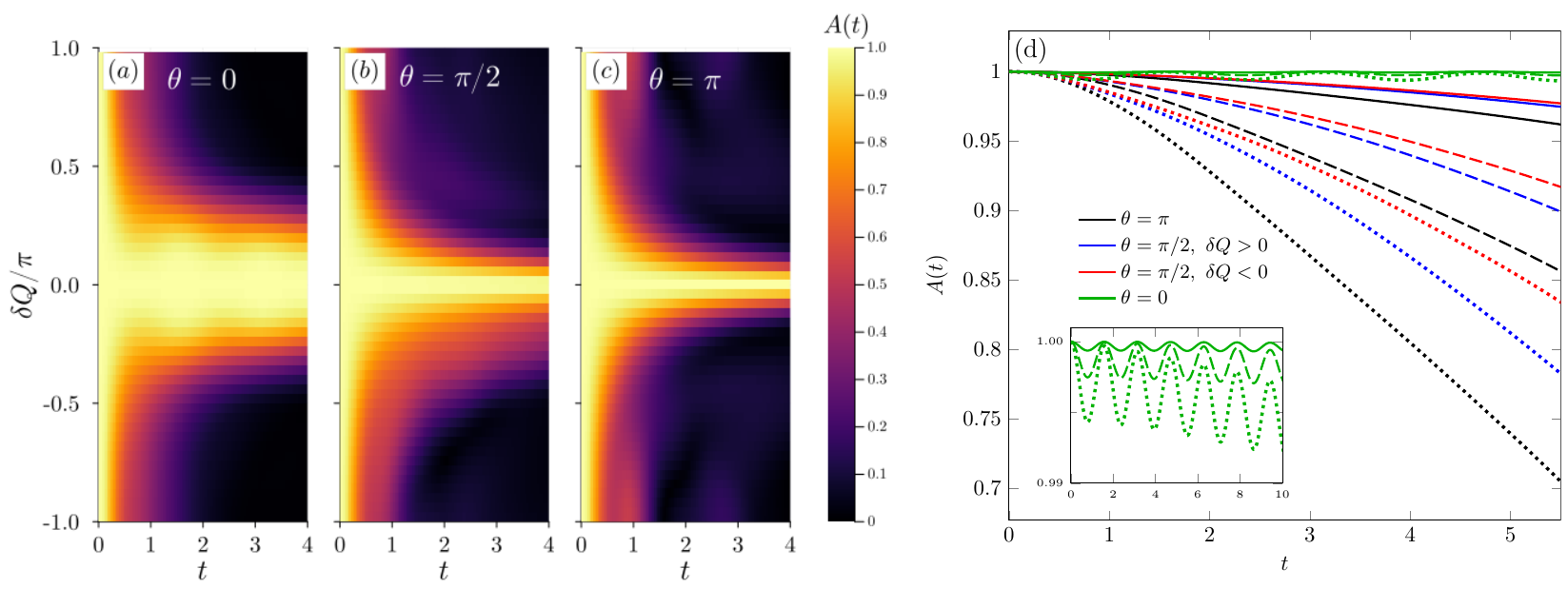}
  \caption{Amplitude $A(t)$ calculated with the iTEBD as a function of time $t$ and wave number $Q$. Model parameters are $U=4$ and $\theta = 0$, $\pi/2$ and $\pi$ in panels (a), (b) and (c), respectively. Panel (d) gives closer view for wave numbers near $Q_s$, with solid, dashed and dotted lines corresponding to $|\delta Q|/\pi=0.016$, $0.032$ and $0.048$, respectively. The inset highlights the slower decay and the oscillations for $\theta = 0$.}
  \label{fig:decay_all}
\end{figure*}

\section{Model and method}
We consider the one-dimensional anyon-Hubbard model, which has the following representation using boson operators $\hat{b}_j$~\cite{Keilmann2011}:
\begin{align}
  \hat{H} &= -t_h \sum_j \left( \hat{b}_j^\dagger \hat{b}_{j+1}^{\phantom{\dagger}} e^{i \theta \hat{n}_j} + \text{H.c.}\right) 
  + \frac{U}{2}\sum_j \hat{n}_j (\hat{n}_j - 1)\, .
  \label{eq:H}
\end{align}
Throughout this work, we use $t_h = 1$ as the unit of energy. 
In terms of anyon operators $\hat{a}_j = \hat{b}_j e^{i \theta \sum_{\ell <j} \hat{n}_\ell}$ fulfilling the deformed commutation relations $\hat{a}_j \hat{a}_{j'}^\dagger - e^{i \theta \text{sgn}(j - j')} \hat{a}_{j'}^\dagger \hat{a}_j = 0$  for $j \neq j'$, the hopping term becomes $-t_h \sum_j ( \hat{a}_j^\dagger \hat{a}_{j+1}^{\phantom{\dagger}} + \text{H.c.})$. The density-dependent phase factor in Eq.~\eqref{eq:H} can therefore be interpreted as a statistical phase $\theta$ of one-dimensional anyons. 
As particular limits, these anyons include bosons ($\theta = 0$) and pseudo-fermions ($\theta = \pi$), which act like bosons on-site but otherwise fulfill the anticommutation relations of fermions.

We assume that the local occupation numbers are restricted to a maximum of $2$ particles. Such a constraint may be imposed, e.g., in experimental realizations with assisted Raman tunneling in optical lattices~\cite{Keilmann2011}. 
The anyon-Hubbard model then hosts a tower of scar states obtained by successive applications of the operator $\sum_j e^{iQ_{s}j} (\hat{b}_j^{\dagger})^2$, starting from the empty state with no particles~\cite{PhysRevLett.123.147201,bonkhoff2026symmetryintegrabilityanyonhubbardmodel}. 
Here, the wave number $Q_s = \pi - \theta$ of the quasiparticles depends on the statistical parameter of the anyons. Without the three-body constraint, only the first two states of the tower are eigenstates and many-body scars.

The scarred subspace includes product states of the form
$\propto \otimes_{j=1}^N \left( |0\rangle_j + e^{i Q_s j} \xi |2 \rangle_j \right) $, 
where $N$ is the number of sites. 
Here, we focus on states with $\xi = 1$, corresponding to unit filling, 
and allow the wave number to deviate from $Q_s$:
\begin{align}
  | Q \rangle &= \frac{1}{2^{N/2}} \bigotimes_{j=1}^N \left( |0\rangle_j + e^{i Q j} | 2 \rangle_j \right) \, .
  \label{eq:psiQ}
\end{align}
For $Q=Q_s$, we have $\langle Q_s(t) | \hat{A}_{j,Q,t} | Q_s(t) \rangle = 1$ with $|Q_s(t)\rangle = e^{-i\hat{H}t} |Q_s\rangle$ 
and time-dependent local operators 
$\hat{A}_{j,Q,t} = e^{i (Q j - Ut)} | 2 \rangle \langle 0 |_j + e^{-i (Q j - Ut)} | 0 \rangle \langle 2 |_j $, 
i.e., the states remain maximally ordered with regard to $\hat{A}_{j,Q,t}$ during the time evolution. 
Non-scar states with $Q \neq Q_s$ are instead expected to thermalize, leading to a decay of the amplitude 
\begin{align}
  A(t) &= \langle Q(t) | \hat{A}_{j,Q,t} | Q(t) \rangle \, ,
  \label{eq:amplitude}
 \end{align}
which is discussed below. That $A(t)$ is independent of the site $j$ where the operator $\hat{A}_{j,Q,t}$ is evaluated follows from the particle-number conservation of $\hat{H}$ and the definition of the initial state in Eq.~\eqref{eq:psiQ}. It can furthermore be shown that $A(t)$ is invariant under parameter changes $(Q, \theta) \rightarrow (-Q, -\theta)$ or $U \rightarrow -U$~\cite{SM}. 
The perturbed scar states obtained by shifting $Q$ are similar to the asymptotic many-body scars considered in Ref.~\cite{AsymptoticMBS}. However, here the momentum $Q$ of all quasiparticle operators is changed, while the asymptotic many-body scars are obtained by applying a single quasiparticle operator with different momentum to an exact scar state $|Q_s\rangle$. Some details on the asymptotic many-body scars in the anyon-Hubbard model are given in the Supplemental Material~\cite{SM}.

One may simplify the problem by adding a chemical potential term $-\frac{U}{2}\sum_j \hat {n}_j$ to the Hamiltonian and applying a gauge transformation $\hat{b}_j \rightarrow \hat{b}_j e^{i Qj/2}$, which yields
\begin{align}
  \hat{H}'(Q) = &-t_h \sum_j \left( \hat{b}_j^\dagger \hat{b}_{j+1}^{\phantom{\dagger}} e^{i (\theta \hat{n}_j + Q/2)} + \text{H.c.}\right) \nonumber \\ 
  & + \frac{U}{2}\sum_j \hat{n}_j (\hat{n}_j - 2)\, .
  \label{eq:Hmod}
\end{align}
The amplitude $A(t)$ is then the expectation value of the operator $ |2 \rangle \langle 0 |_j + |0 \rangle \langle 2|_j $ evaluated in the state $e^{-i \hat{H}'(Q) t} | Q \,{=}\, 0\rangle$ that is translation invariant and therefore allows for the use of the infinite time-evolving block-decimation (iTEBD) algorithm~\cite{iTEBD}. 
Since the initial state has a fixed particle-number parity on each site and $[\hat{H}'(Q), \sum_j \hat{n}_j] = 0$, 
we can use the particle-number parity as a quantum number to speed up the iTEBD simulations.
The added chemical potential is not required to use the iTEBD, but it simplifies the discussion of the results as it makes the operator for the amplitude $A(t)$ time independent.

Our iTEBD simulations employ a second-order Suzuki-Trotter decomposition with time step $0.02$.  
Unless stated otherwise, the truncation error is kept below $5\cdot10^{-8}$. The required bond dimension $m$ depends strongly on the model parameters and the considered time range, with $m = 5000$ being the largest value used in this work.

\begin{figure}[tb]
  \centering
  \includegraphics[width=1\linewidth]{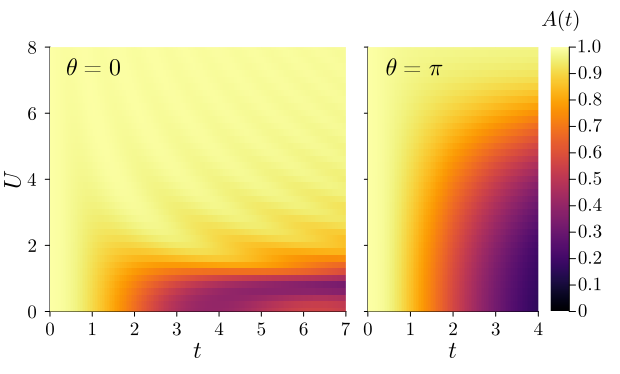}
  \caption{$U$ dependence of the amplitude decay for bosons and pseudo-fermions. The wave number shift is $\delta Q / \pi= 0.1$.}
  \label{fig:Udep}
\end{figure}

\section{Amplitude decay}
To investigate the thermalization of states $|Q\rangle$ 
with wave numbers $Q \neq Q_s$, we consider the decay of the amplitude $A(t)$ defined in Eq.~\eqref{eq:amplitude}. 
Another possible local order parameter would be the operator $|0\rangle \langle 0|_j + |2\rangle \langle 2|_j$, which measures the leakage into the single-occupied subspace. 

Figure~\ref{fig:decay_all} shows the time evolution of $A(t)$ for $U=4$ and different statistical phases $\theta$. 
In each case, $A(t)$ decreases quickly for sufficiently large perturbations $\delta Q = Q-Q_s$ to the scar states. 
However, while the amplitude remains relatively stable for small $|\delta Q|$ if the particles are bosons, it decays rapidly already for small $|\delta Q |$ 
in the case of pseudo-fermions. For anyons with $\theta = \pi/2$ we observe an intermediate behavior, 
but in contrast to boson and pseudo-fermion systems, $A(t)$ becomes highly asymmetric in $\delta Q$, with a slower decay for $\delta Q < 0$.

 The results in Fig.~\ref{fig:decay_all} are for an intermediate strength of the Bose-Hubbard interaction. 
 To analyze the effect of the interaction strength, we have calculated 
 $A(t)$ for $0 \leq U \leq 8$ at fixed small shift of the wave number $\delta Q / \pi = 0.1$ (see Fig.~\ref{fig:Udep}). 
A large enough Bose-Hubbard interaction turns the number of doubly occupied sites into an approximately conserved quantity, which can significantly change
the equilibration dynamics~\cite{doi:10.1126/sciadv.adv3255}. 
In the present setting, 
this causes the scar state to become more stable as the limit $U \rightarrow \infty$ is approached. For $U=8$, 
$A(t)$ indeed remains close to $1$ at least for times $t \leq 4$, regardless of $\theta$. 
In the region of weak to intermediate interaction, however, the 
statistical phase $\theta$ strongly influences the decay of the amplitude. 
While $A(t)$ decreases rapidly for pseudo-fermions, with relatively weak dependence on $U$, the scar states for bosons become much more stable as the interaction is increased to $U \gtrsim 1.5$. 
In this quasi-stable regime for bosons, $A(t)$ also exhibits long-lived oscillations with angular frequency $U$ and amplitude scaling like $\delta Q^2$.

 \begin{table}[tb]
   \centering
   \setlength{\tabcolsep}{10pt}
   \begin{tabular}{rc}
     \rotatebox[origin=c]{90}{$\theta = 0$, $t=4$} \hspace{-6mm} &
     $\begin{array}{c}
       \texttt{\colp{++++++++++++++++}\colm{-}\colp{+}\colm{-}\textbf{1}\colm{-}\textbf{1}\colp{++++++++++}} \\
       \texttt{\colp{++++++++++++++++++++++++}\textbf{11}\colp{++++++}} \\
       \texttt{\colp{++++}\colm{-}\colp{+}\colm{-}\colp{+++++++++++++++++++}\textbf{11}\colp{++++}} \\
       \texttt{\colp{++++++++++++++++++++}\textbf{11}\colp{++++}\textbf{11}\colp{++++}} \\
       \texttt{\colp{++++}\textbf{11}\colp{++++++++++}\textbf{11}\colp{++++++++++++++}}
     \end{array}$ \\[9mm] \hline \\\\[-3.5\medskipamount]
     \rotatebox[origin=c]{90}{$\theta = \pi$, $t=2$} \hspace{-6mm} &
     $\begin{array}{c}
       \texttt{\colm{---------}\colp{+}\colm{-}\textbf{1}\colp{+++}\textbf{1}\colm{-}\textbf{1}\colp{++}\textbf{1}\colm{----}\colp{+}\textbf{1}\colp{+}\textbf{1}\colm{---}} \\
       \texttt{\colp{+++++++++}\textbf{1}\colm{------}\textbf{11}\colm{-}\textbf{1}\colp{++++++++++++}} \\
       \texttt{\colp{+++++++++++}\textbf{1}\colm{-}\textbf{1}\colp{++++++++++}\textbf{1}\colm{-}\textbf{1}\colp{+++++}} \\
       \texttt{\colp{++++++++++++++++++++++}\textbf{1}\colm{--}\textbf{1}\colp{+++}\textbf{11}\colp{+}} \\
       \texttt{\colm{-----}\textbf{1}\colp{++++++++++++}\textbf{1}\colm{---}\textbf{1}\colp{+++++++++}}
     \end{array}$
   \end{tabular}
   \caption{Some representative samples taken from a $32$-site block of the infinite MPS in the iTEBD simulations. The model parameters were $U=4$ and $\delta Q / \pi = 0.1$.}
   \label{tab:samples}
 \end{table}

To examine the decay of the amplitude $A$ it is useful to consider a different basis for the local Hilbert spaces given by the states $|\texttt{\textpm}\rangle = \frac{1}{\sqrt{2}}\left( |0\rangle \pm |2\rangle \right)$ and $|1\rangle$. 
 The initial state then becomes $|Q\,{=}\,0\rangle = \otimes_j |\texttt{+} \rangle_j$ when using the alternate representation in Eq.~\eqref{eq:Hmod}. 
Under evolution with 
$\hat{H}'(Q)$, pairs of sites transition from the $|\texttt{++}\rangle$ to the $|\texttt{11}\rangle$ state. To qualitatively analyze the further time evolution of such perturbations for small $|\delta Q \rangle$, we consider the representative states 
\begin{align}
  |\psi_{11}\rangle &= \frac{1}{\sqrt{N}} \sum_{j=1}^N |...\texttt{++}\underset{j}{\texttt{1}} \texttt{1++}...\rangle \, , \label{eq:state11} \\
  |\psi_{1\pm1}\rangle &= \frac{1}{\sqrt{N}} \sum_{j=1}^N |...\texttt{++}\underset{j}{\texttt{1}} \texttt{\textpm 1++}...\rangle \, 
  \label{eq:state1+1}
\end{align}
generated to first and second order in $\hat{H}'(Q)$, respectively. 
Here, $j$ indicates the location of the perturbed sites. 
The matrix elements of the Hamiltonian between those states are~\cite{SM}
\begin{align}
  T_\pm &= \langle \psi_{1\pm 1} | \hat{H}'(Q_s + \delta Q) | \psi_{11} \rangle \nonumber \\
  &= t_h \Big[ \cos \left(\frac{\delta Q}{2} \right) \sin \left(\frac{\theta}{2} \right)(-1 \pm 2) \nonumber \\ 
    & \hspace*{1cm} + \sin \left(\frac{\delta Q}{2} \right) \cos \left(\frac{\theta}{2} \right)(1 \pm 2) \Big]   \, .
  \label{eq:matels}
\end{align}
In the boson case $\theta = 0$, destructive interference between hopping processes involving 
$|\texttt{11}\rangle$ pairs separated by one site lead to a vanishing first term, while the second one is small for weak perturbations $\delta Q$. 
For pseudo-fermions, on the other hand, the interference in the first term is constructive and the excitation can spread easily, partially flipping the order along the way and thus leading to a quick decay of the amplitude. 
Equation~\eqref{eq:matels} also indicates that for anyons with $0 < \theta < \pi$ the hopping amplitudes become increasingly asymmetric in $\delta Q$ as $|\delta Q|$ increases, in agreement with the results in Fig.~\ref{fig:decay_all}(d). 

To check the simple picture above, one may inspect the time-evolved states in the iTEBD simulations, for example by taking samples from the infinite MPS that emulate a measurement in the $\{\texttt{+},\texttt{-},\texttt{1}\}$ basis~\cite{Stoudenmire_2010}. Table~\ref{tab:samples} displays a few such samples for parameters also used in Fig.~\ref{fig:Udep}. For $\theta = \pi$, one can clearly see $|\texttt{1}\rangle$ sites acting as domain walls between $|\texttt{+}\rangle$ and $|\texttt{-}\rangle$ regions, while for $\theta = 0$, mostly isolated perturbations are observed.
This confirms that the qualitative difference between bosons and pseudo-fermions can be attributed to the interference effect described by Eq.~\eqref{eq:matels}. For finite systems, it can also be seen in the perturbative expression for the fidelity with the initial state~\cite{SM}.

\begin{figure}[tb]
  \centering
  \includegraphics[width=1\linewidth]{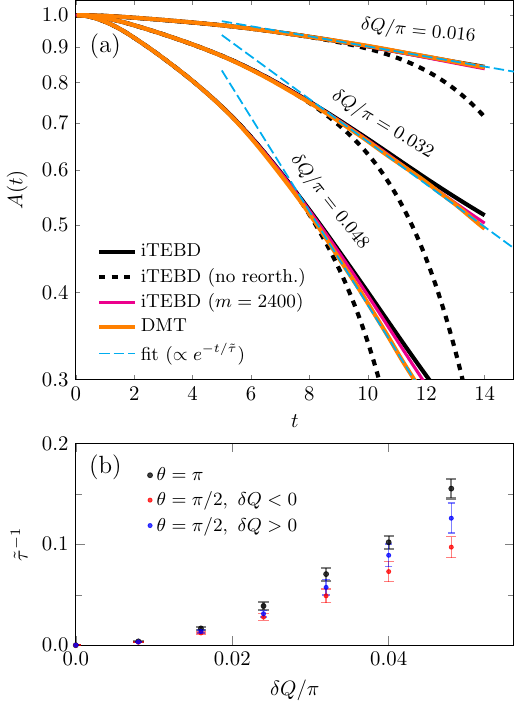}
  \caption{(a) Time evolution of the amplitude for parameters $U=4$ and $\theta = \pi$ with a logarithmic scale for the $y$-axis. For each shift $\delta Q$, the results for the iTEBD and the DMT methods are compared. The maximum bond dimension is $m=1200$ except where noted differently. An exponential fit to the DMT results is used to obtain an approximate decay rate $\tilde{\tau}^{-1}$, which is shown in panel (b) as a function of the wave number shift $\delta Q$. The error bars indicate the minimum and maximum  value for $\tilde{\tau}^{-1}$ if the fitting interval is varied over $[t_{\text{min}},t_{\text{min}}+2]$ with $t_{\text{min}} \in [8,12]$. Similar data is included for $\theta = \pi / 2$.}
  \label{fig:dmt}
\end{figure}

\begin{figure*}[tb]
  \centering
  \includegraphics[width=1\linewidth]{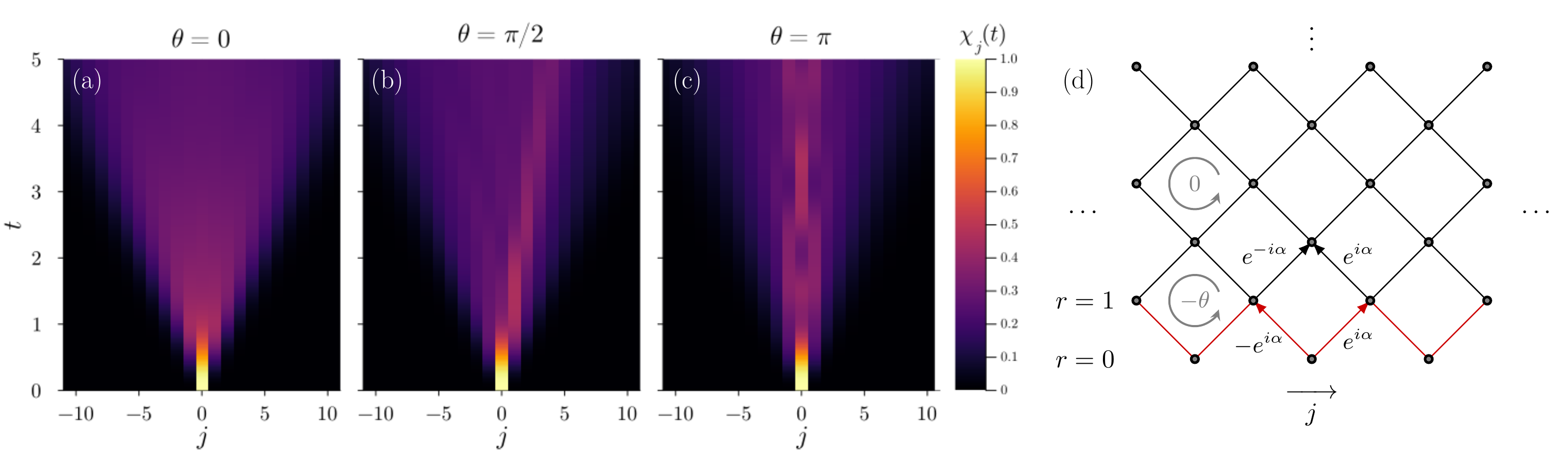}
  \caption{(a)--(c) Holevo information $\chi_j(t)$ after flipping the order of a scar state $|Q_s\rangle$ at site $0$. The interaction strength is $U=2$. (c) Fock space graph for the subspace discussed in the main text. The hopping amplitudes of the fictitious particle depend on the phase $\alpha = \frac{\pi - \theta}{2}$. The total flux through the tiles is $-\theta$ at the bottom of the lattice and $0$ otherwise. A similar graph describes the two-particle subspace of the anyon-Hubbard model~\cite{bonkhoff2026symmetryintegrabilityanyonhubbardmodel}.}
  \label{fig:holevo}
\end{figure*}

Bounds for the thermalization time $\tau$ of local observables in weakly perturbed many-body scars have been derived using general analytic arguments~\cite{PhysRevResearch.2.033044,2hjm-m1v9}. For small $|\Delta Q|$, the size of the term $H'(Q_s) - H'(Q)$ is approximately linear in $|\delta Q|$, which gives a lower bound $\tau \sim |\delta Q|^{-\gamma}$, 
where $\gamma = -1/2$ and $\gamma=-1$ according to Refs.~\cite{PhysRevResearch.2.033044} and~\cite{2hjm-m1v9}, respectively. 
A problem in calculating the thermalization time $\tau$ numerically is the limited time scale accessible with MPS methods like the iTEBD due to the growth of entanglement after a global quench. To nevertheless obtain an estimate for $\tau$, we accept a larger truncation error in the simulations and
check if the behavior of $A(t)$ at long times $t$ stays consistent as the maximum bond dimension $m$ is increased.
To improve the stability of the iTEBD simulations, we use the reorthogonalization procedure of Ref.~\cite{PhysRevB.78.155117}.

Figure~\ref{fig:dmt}(a) presents iTEBD data for model parameters $U=4$ and $\theta = \pi$.
Without reorthogonalization, effects of the MPS truncation become apparent around $t=8$, where $A(t)$ drops off sharply. Adding the reorthogonalization leads to a slower decay of $A(t)$ at long times that is well approximated by an exponential function $\propto e^{-t/\tilde{\tau}}$, with $\tilde{\tau}$ not changing much between $m=1200$ and $m=2400$. 
To support the iTEBD calculations, we did simulations using the density-matrix-truncation (DMT) method of Ref.~\cite{PhysRevB.97.035127}, which is based on a
matrix-product-operator representation of the density matrix. It was devised to better capture the dynamics of thermalizing systems by employing a modified truncation scheme that conserves the reduced density matrices of small blocks of contiguous sites and the trace. Here, we work directly in the thermodynamic limit and periodically reorthogonalize the state as in the iTEBD. 
Although using the DMT in the thermodynamic limit removes the guarantees in the truncation since it is applied on all even or odd bonds simultaneously, we expect that it still leads to a more controlled approximation for long times than the standard truncation based on the Frobenius norm. 
As shown in Fig.~\ref{fig:dmt}(a), the
DMT simulations yield an approximately exponential decay that agrees with the iTEBD results. We therefore take the $\tilde{\tau}$ value obtained from an exponential fit as an estimate for the thermalization time. 
It should be noted, however, that these estimates become less reliable as $|\delta Q|$ decreases, since the exponential behavior is effectively extrapolated to increasingly long times. In addition, $\tilde{\tau}$ obviously depends on the choice of the fitting window. 

With the caveats mentioned above, the results in Fig.~\ref{fig:dmt}(b) suggest that the decay rate $\tau^{-1}$ vanishes faster than linearly for small perturbations. This is consistent with the general bounds, but would mean that they are not tight in this case. 
For $\theta = \pi/2$, the results are similar, but the decay rates are slightly smaller and depend on the sign of the momentum shift $\delta Q$. 
We have not calculated $\tilde{\tau}^{-1}$ for $\theta = 0$, since this would require extending the simulations to much longer times, for which the validity of the MPS approximation becomes increasingly uncertain.

\section{Information scrambling after local perturbation}
Quantum information scrambling in many-body scar states has recently been investigated for the PXP model~\cite{PhysRevResearch.4.023095}. 
As a diagnostic, the Holevo information
\begin{align}
  \chi_j(t) &= S\left(\frac{\rho_j(t) + \rho_j^\prime(t)}{2}\right) - \frac{S\big(\rho_j(t)\big) + S\big(\rho_j^\prime(t)\big)}{2}
\end{align}
was considered, where $\rho_j(t)$ and $\rho_j^\prime(t)$ are the reduced density matrices at site $j$ for two different quantum states and $S(\rho) = - \text{Tr}\big( \rho \log_2(\rho) \big)$ is the von Neumann entropy. If the two states initially differ only by a local perturbation, $\chi_j(t)$ indicates how this information is scrambled during the time evolution. 
For the PXP model, locally flipping the N\'eel order in a scar state as a perturbation leads to 
Holevo information dynamics with a linear light cone, which is typical of the dynamics of quantum systems with local interactions, and long-lived oscillations that do not occur in generic high-energy states~\cite{PhysRevResearch.4.023095}. 
As a related setting, we here consider the effect of flipping the order in the states $|Q_s \rangle$ by applying an operator $e^{i \pi \hat{n}_0 / 2}$ at site $0$. For the numerical simulations, we use the time-evolving block-decimation algorithm for finite systems~\cite{TEBD}. 
We note that the dynamics of local perturbations on top of many-body scars have also been studied in the context of quasi-solitons in the PXP model~\cite{Kerschbaumer2026}.

As shown in Fig.~\ref{fig:holevo}(a)--(c), the Holevo information $\chi_j(t)$ exhibits the expected linear light cone. 
While this light cone is mostly featureless for bosons, there is a noticeable enhancement of $\chi_j(t)$ near $j=0$ for pseudo-fermions that persists up to intermediate times. 
Since this enhancement becomes weaker for larger $t$, we expect that it will disappear for long-enough times as the system locally equilibrates. 
For anyons with $\theta = \pi/2$, $\chi_j(t)$ is increased for $j> 0$ along a line that corresponds to a lower velocity than the butterfly velocity of the light cone. To gain a qualitative understanding of these results it is useful to ignore the effect of the particle number on the matrix elements of the hopping terms, i.e., replace the boson with spin-1 operators as $\hat{b}_j^\dagger \hat{b}_{j+1} \rightarrow \hat{S}_j^- \hat{S}_{j+1}^+$ while using the obvious mapping between the local Hilbert spaces. 
In this simplified picture, the perturbed state remains within the subspace consisting of states $|...\texttt{++-++}...\rangle$ with a single minus site and states $|...\texttt{++1--}...\texttt{--1++}...\rangle$ with a pair of domain walls, 
which can be traced back to an SU(2) symmetry of the spin-1 XY chain~\cite{Atsuhiro_Kitazawa_2003}. 
The time evolution can therefore be viewed as the dynamics of a particle with two coordinates: 
the center of mass $j$ and the relative position of the domain walls $r \geq 0$, with distance $r = 0$ meaning a state with only one minus site. 
Figure~\ref{fig:holevo}(d) shows the corresponding lattice. For $\theta = \pi$, destructive interference between the paths starting from the left and the right hopping leads to part of the wave function staying localized at small $r$ for intermediate times considered in Fig.~\ref{fig:holevo}(a)--(c). Moreover, when the system is restricted to $r \leq 2$, the hopping terms describe a model on a one-dimensional rhombic lattice with a flat band~\cite{PhysRevLett.81.5888,PhysRevLett.116.245301} due to Aharonov-Bohm caging. We therefore attribute the enhancement of the Holevo information near $j=0$ to 
a transient localized component with small $r$. 
The appearance of the light cone, on the other hand, is due to the flipping of the order by the moving domain walls, i.e., parts of the wave function with increasing $r$. For $\theta = \pi / 2$, there is also a part of the wave function that remains localized at small $r$ for intermediate times. In contrast to $\theta = \pi$, however, the center of mass $j$ is moving and the enhancement of $\chi_j(t)$ occurs along this trajectory. Moreover, this asymmetry requires a finite interaction because $\chi_j(t)$ is symmetric under simultaneously changing the sign of $U$ and applying a reflection around the perturbed site $j=0$~\cite{PhysRevLett.121.250404}. In the effective model, the interaction amounts to a potential difference $U$ between the sites $r=0$ and the rest of the system.

We note that the above single-particle picture is a specific case of the Fock space caging discussed recently to explain many-body scars~\cite{wz33-vczt,benami2025manybodycagesdisorderfreeglassiness,tan2025interferencecagedquantummanybodyscars}. 
Using this framework, additional scars of the spin-1 XY chain have been pointed out in Ref.~\cite{4tv9-q7g7}. 
These Fock space cage (FSC) states correspond to states localized at fixed $r$ values in our notation. 
In the actual boson or anyon model with the correct hopping terms, such FSC scars exist regardless of $\theta$, but only for $r \leq 1$. However, because of the shift of the wave number with $\theta$, they only coincide with the states~\eqref{eq:state11} if $\theta = 0$, which explains the different behavior under a shift of the wave number $Q$.

\section{Conclusions}
We numerically investigated the dynamics of perturbed many-body scars in the anyon-Hubbard model with a three-body constraint, demonstrating 
that the statistical phase $\theta$ of the anyons can have a strong impact by tuning between constructive and destructive interference in the Fock-space graphs. 
For a global perturbation corresponding to
a shift of the wave number in the tower of states, equilibration becomes much faster as the anyons change from bosons to pseudo-fermions. In contrast,
scar states with a flipped order at one site are more stable for pseudo-fermions, with the perturbation remaining partially localized because of an approximate Aharonov-Bohm cage. The latter is observed clearly in the Holevo information dynamics characterizing the scrambling of quantum information.

\section*{acknowledgments}
The authors gratefully acknowledge the scientific support and HPC resources provided by the Erlangen National High Performance Computing Center (NHR@FAU) of the Friedrich-Alexander-Universit\"at Erlangen-N\"urnberg (FAU). The hardware is partially funded by the German Research Foundation (DFG).

MPS simulations were performed using the ITensor library~\cite{itensor}.

\FloatBarrier

\bibliography{refs}

\end{document}


\title{Supplemental Material}

\maketitle

\section{Dynamical symmetries}
It can be shown that the amplitude $A(t) $ defined in Eq.~(3) of the main text is invariant under parameter changes $(Q, \theta) \rightarrow (-Q, -\theta)$ or $U \rightarrow -U$~\cite{PhysRevLett.121.250404}. The derivation is based on the symmetry of the Hamiltonian under
\begin{align}
  \mathcal{K} &= e^{i\theta \sum_j \hat{n}_j(\hat{n}_j-1)/2} \mathcal{I} \mathcal{T} \, ,
\end{align}
where $\mathcal{I}$ is a spatial reflection and $\mathcal{T}$ the time-reversal operation~\cite{PhysRevLett.118.120401}, and the expressions
\begin{align}
  \mathcal{P} \hat{H}_{\theta, U} \mathcal{P}^\dagger = -\hat{H}_{\theta, -U}, \ \ \mathcal{T} \hat{H}_{\theta, U} \mathcal{T}^{-1} = \hat{H}_{-\theta, U} \, ,
\end{align}
for the number parity operator $\mathcal{P} = e^{i \pi \sum_r \hat{n}_{2r +1}}$ and the time-reversal operator. In this section, we make it explicit by a subscript when a quantity depends on the parameters $\theta$, $U$ and $Q$, and hence denote the amplitude by $A_{\theta, U, Q}(t)$. 
The transformations act on the operator $\hat{A}_{j,Q,t,U} = e^{i (Q j - Ut)} | 2 \rangle \langle 0 |_j + e^{-i (Q j - Ut)} | 0 \rangle \langle 2 |_j $ as follows: 
\begin{align}
  \mathcal{K} \hat{A}_{j,Q,t,U} \mathcal{K}^{-1} &= e^{i (Q j + Ut + \theta)} | 2 \rangle \langle 0 |_j + e^{-i (Q j + Ut  + \theta)} | 0 \rangle \langle 2 |_j \\
  &= e^{i  \theta \hat{N} /2} \hat{A}_{j,Q,t,-U} e^{- i \theta \hat{N}  /2} \, , \\
  \mathcal{P} \hat{A}_{j,Q,t,U} \mathcal{P}^{\dagger} &= \hat{A}_{j,Q,t,U} \, , \\
  \mathcal{T} \hat{A}_{j,Q,t,U} \mathcal{T}^{-1} &= \hat{A}_{j,-Q,t,-U} \, . 
\end{align}
where $\hat{N} = \sum_j \hat{n}_j$. For the states $| Q \rangle$, we have 
\begin{align}
  \mathcal{K} | Q \rangle &= e^{i \sum_j \theta \hat{n}_j(\hat{n}_j-1)/2} | Q \rangle = e^{i \theta \hat{N} /2} | Q \rangle \, ,\\
  \mathcal{P} | Q \rangle &= | Q \rangle \, , \\
  \mathcal{T} | Q \rangle &= | {-}Q \rangle \, .
\end{align}
Using these relations and the fact that $\hat{A}_{j,Q,t,U}$ is a Hermitian operator, we obtain for the amplitude 
\begin{align}
  A_{\theta , U, Q} (t) &= \langle Q | e^{i\hat{H}_{\theta,U} t} \hat{A}_{j,Q,t,U} e^{-i\hat{H}_{\theta,U} t} | Q \rangle \\
  &= \langle Q |  \mathcal{K}^{-1} \mathcal{K} e^{i\hat{H}_{\theta,U} t} \mathcal{K}^{-1} \mathcal{K} \hat{A}_{j,Q,t,U}\mathcal{K}^{-1} \mathcal{K} e^{-i\hat{H}_{\theta,U} t}  \mathcal{K}^{-1} \mathcal{K} | Q \rangle \\
  &= \langle Q | e^{-i \theta\hat{N}/2}  e^{-i\hat{H}_{\theta,U} t} e^{i \theta  \hat{N} /2} \hat{A}_{j,Q,t,-U} e^{- i \theta \hat{N} /2}  e^{i\hat{H}_{\theta,U} t} e^{i \theta \hat{N} / 2} | Q \rangle  \\
  &= \langle Q | e^{-i\hat{H}_{\theta,U} t} \hat{A}_{j,Q,t,-U} e^{i\hat{H}_{\theta,U} t} | Q \rangle \, .
\end{align}
Symmetry under $U \rightarrow -U$ follows by inserting the parity transformation:
\begin{align}
  A_{\theta , U, Q} (t) &= \langle Q | \mathcal{P}^{\dagger}\mathcal{P}  e^{-i\hat{H}_{\theta,U} t} \mathcal{P}^{\dagger}\mathcal{P} \hat{A}_{j,Q,t,-U} \mathcal{P}^{\dagger}\mathcal{P} e^{i\hat{H}_{\theta,U} t} \mathcal{P}^{\dagger}\mathcal{P} | Q \rangle \\
  &= \langle Q | e^{i\hat{H}_{\theta,-U} t} \hat{A}_{j,Q,t,-U} e^{-i\hat{H}_{\theta,-U} t} | Q \rangle \\
  &= A_{\theta, -U, Q}(t) \, ,
\end{align}
while symmetry under $(Q, \theta) \rightarrow (-Q, -\theta)$ is derived from the time-reversal transformation:
\begin{align}
  A_{\theta , U, Q} (t) &= \langle Q | \mathcal{T}^{-1}\mathcal{T}  e^{-i\hat{H}_{\theta,U} t} \mathcal{T}^{-1}\mathcal{P} \hat{A}_{j,Q,t,-U} \mathcal{T}^{-1}\mathcal{T} e^{i\hat{H}_{\theta,U} t} \mathcal{T}^{-1}\mathcal{T} | Q \rangle \\
  &= \langle  {-}Q | e^{i\hat{H}_{-\theta,U} t} \hat{A}_{j,-Q,t,U} e^{-i\hat{H}_{-\theta,U} t} | {-}Q \rangle \\
  &= A_{-\theta, U, -Q}(t) \, .
\end{align}

\section{Derivation of Eq.~(7)}
The boson operators act as follows on the local basis states:
\begin{align}
  \hat{b}|\texttt{\textpm}\rangle &= \pm | 1 \rangle \, , \ \ \hat{b}^\dagger | \texttt{\textpm} \rangle = \frac{1}{\sqrt{2}} | 1 \rangle \, , \ \ \hat{b} |1\rangle = \frac{1}{\sqrt{2}}\left( |\texttt{+}\rangle +  |\texttt{-}\rangle \right) \, , \ \ \hat{b}^\dagger | 1 \rangle = |\texttt{+}\rangle - |\texttt{-}\rangle \, .
\end{align}
For the action of the hopping operator $\hat{h} = \hat{b}_1^\dagger \hat{b}_{2}^{\phantom{\dagger}} e^{i (\theta \hat{n}_1 + Q/2)} + \text{H.c.}$ on a pair of sites one thus obtains
\begin{align}
  \hat{h} | \texttt{+1} \rangle &= \left(\frac{1}{2}e^{iQ/2}  + e^{-iQ/2 - i \theta} \right) | \texttt{1+} \rangle + \left(\frac{1}{2}e^{iQ/2} - e^{-iQ/2 - i \theta} \right) | \texttt{1-} \rangle \, , \\
  \hat{h} | \texttt{1+} \rangle &= \left(\frac{1}{2}e^{-iQ/2} + e^{iQ/2 + i \theta} \right) | \texttt{+1} \rangle + \left(\frac{1}{2}e^{-iQ/2} - e^{iQ/2 + i \theta} \right) | \texttt{-1} \rangle \, ,
\end{align}
which can be used to evaluate the matrix elements of the Hamiltonian for the states defined in Eqs.~(7) and (8) of the main text: 
\begin{align}
  \langle \psi_{1\pm 1} | \hat{H}'(Q_s + \delta Q) | \psi_{11} \rangle &= -t_h \left(\frac{1}{2}e^{iQ/2} \pm e^{-iQ/2 - i \theta} + \frac{1}{2}e^{-iQ/2} \pm e^{iQ/2 + i \theta} \right) \\
  &= -t_h \left[ \cos\left(\frac{Q}{2}\right) \pm 2 \cos\left(\frac{Q}{2} + \theta \right) \right] \\
  &= -t_h \left[ \cos\left(\frac{\pi}{2} - \frac{\theta}{2} + \frac{\delta Q }{2}\right) \pm 2 \cos\left(\frac{\pi}{2} + \frac{\theta}{2} + \frac{\delta Q }{2} \right) \right] \\
  &= -t_h \left[ \sin\left(\frac{\theta}{2} - \frac{\delta Q }{2}\right) \mp 2 \sin\left(\frac{\theta}{2} + \frac{\delta Q }{2} \right) \right] \\
  &= t_h \left[\left(1  \pm 2 \right)  \sin \left( \frac{\delta Q}{2} \right) \cos\left(\frac{\theta}{2}\right) + \left(-1  \pm 2 \right) \cos \left( \frac{\delta Q}{2} \right) \sin\left(\frac{\theta}{2}\right)  \right] \, ,
\end{align}
where we used $Q = Q_s + \delta Q = \pi - \theta + \delta Q$.

\section{Asymptotic many-body scars}
We assume open boundary conditions in the following. The unnormalized many-body scar states $|\tilde{n}\rangle$ are created by repeated application of the operator 
\begin{align}
  \hat{J}_{Q_s}^+ &= \sum_{j=1}^N e^{i Q_s j} \left(\hat{b}_j^{\dagger}\right)^2 \, ,
\end{align}
where $Q_s = \pi - \theta$, to the vaccum state:
\begin{align}
  |\tilde{n}\rangle &= \left(\hat{J}_{Q_s}^+\right)^n | 0 \rangle \, .
  \label{eq:nstate}
\end{align}
The normalized versions of these states are $|n\rangle = |\tilde{n}\rangle / \sqrt{\langle \tilde{n} |\tilde{n}\rangle }$. 
An asymptotic many-body scar state is obtained by applying a quasiparticle operator with shifted momentum $Q\neq Q_s$ that is an integer multiple of $2\pi/N$ on a state $|n\rangle$~\cite{AsymptoticMBS}:
\begin{align}
  |n,Q \rangle &= c \hat{J}_{Q}^+ |n\rangle .
\end{align}
A normalization $c$ is included so that $\langle n,Q  |n,Q \rangle = 1$. 
Following the steps shown in the Supplemental Material of Ref.~\cite{AsymptoticMBS}, we first calculate $c$:
\begin{align}
  \langle n |  \hat{J}_{Q}^- \hat{J}_{Q}^+ |n\rangle &= \sum_{j,\ell} e^{i Q (j - \ell)} \langle n | \hat{b}_{\ell}^2 \big(\hat{b}_j^{\dagger}\big)^2 |n\rangle \\
  &= \sum_j \langle n | \hat{b}_j^2 \big(\hat{b}_j^{\dagger}\big)^2 |n\rangle + \sum_j \sum_{\ell \neq j}  e^{i Q (j - \ell)} \langle n | \hat{b}_{\ell}^2 \big(\hat{b}_j^{\dagger}\big)^2 |n\rangle \\ 
  &= 2 N \frac{N-n}{N} + \sum_j \sum_{\ell \neq j}  e^{i \delta Q (\ell -j)}\frac{2 (N-n)n}{N(N-1)}\\ 
  &= 2 (N-n) - 2 N \frac{(N-n)n}{N(N-1)}  \\
  &= 2 (N-n)\left(1 - \frac{n}{N-1}\right) \,, \\[2mm]
  \Rightarrow \ \ c &= \sqrt{2(N-n)\left(1 - \frac{n}{N-1}\right) } \, .
\end{align}
Splitting the Hamiltonian into hopping and interaction parts,
\begin{align}
  \hat{H} &= \hat{H}_{\text{hop}} + \hat{H}_U \, , \\
  \hat{H}_{\text{hop}} &= -t_h \sum_{j=1}^{N-1} \left( \hat{b}_j^\dagger \hat{b}_{j+1}^{\phantom{\dagger}} e^{i \theta \hat{n}_j} + \text{H.c.}\right) \, , \\
  \hat{H}_{U} &= \frac{U}{2}\sum_{j=1}^N \hat{n}_j (\hat{n}_j - 1) \, ,
\end{align}
we can write for the variance
\begin{align}
  \langle n ,Q | \hat{H}^2 | n , Q \rangle - \langle n ,Q | \hat{H} | n , Q \rangle^2 &= \langle n ,Q | \hat{H}_{\text{hop}}^2 | n , Q \rangle + \langle n ,Q | \hat{H}_U^2 | n , Q \rangle - \langle n ,Q | \hat{H}_U | n , Q \rangle^2 \\
  &= \langle n ,Q | \hat{H}_{\text{hop}}^2 | n , Q \rangle \, .
\end{align}
It is helpful to calculate the commutator of $\hat{H}_{\text{hop}}$ with the momentum-shifted quasiparticle operator:
\begin{align}
          [\hat{H}_{\text{hop}}, \hat{J}_{Q}^+] &= -t_h  \left( \sum_{j=1}^{N-1} 2 e^{i Q j} e^{-i \theta} |1\rangle \langle 0 |_j  \otimes |1\rangle \langle 0 |_{j+1} +  \sum_{j=2}^{N} 2 e^{i Q j}  |1\rangle \langle 0 |_j  \otimes |1\rangle \langle 0 |_{j-1}   \right) \\          
          &= -t_h \sum_{j=1}^{N-1} 2 \left(e^{i Q j}e^{-i\theta} + e^{i Q (j+1)}\right) |1\rangle \langle 0 |_j \otimes |1\rangle \langle 0 |_{j+1} \, .
\end{align}
With this, we get the variance
\begin{align}          
          \langle n, Q | \hat{H}_{\text{hop}}^2 | n, Q \rangle &= \frac{1}{|c|^2} \langle n | [\hat{H}_{\text{hop}}, \hat{J}_{Q}^+]^\dagger [\hat{H}_{\text{hop}}, \hat{J}_{Q}^+] | n \rangle \\
          &= \frac{1}{|c|^2} (N-1) \cdot \frac{N-n}{N} \cdot \frac{N-n-1}{N-1} \cdot 8 t_h^2 \left[1 + \cos(Q + \theta) \right] \\
          &= 8 t_h^2 \frac{N-1}{N} \sin^2 \left(\frac{\delta Q}{2}\right) \, .
\end{align}
The model therefore has asymptotic many-body scars for every $\theta$, with a variance that depends on $\delta Q$.

\section{Time-dependent perturbation theory}
In second-order of time-dependent perturbation theory, the probability for the system to be in a different state that the initial one $|\psi \rangle$, which is assumed to be an eigenstate of the unperturbed Hamiltonian $\hat{H}_0$, is
\begin{align}
  P(t) &=  \sum_{n \neq \psi} \frac{4 | \langle n^{(0)} | \hat{V} | \psi \rangle |^2}{(E_n^{(0)} - E_\psi^{(0)})^2} \sin^2\left( \frac{(E_n^{(0)} - E_\psi^{(0)}) t}{2} \right) \, ,  
\end{align}
where $\hat{V}$ is the perturbation, $|n^{(0)}\rangle$ are the eigenstates of $\hat{H}_0$, and $E_n^{(0)}$ are the corresponding energies.
To apply this to the decay of the many-body scar states as in Ref.~\cite{PhysRevResearch.2.033044}, we set $\hat{H}_0 = \hat{H}'(Q_s)$ as in Eq.~(4) of the main text, $\hat{V} = \hat{H}'(Q) - \hat{H}'(Q_s)$ and $| \psi \rangle = |\texttt{++}...\texttt{+}\rangle$. For $\theta = 0$, only one state $| n^{(0)} \rangle$ contributes. This is the state in Eq.~(5) of the main text, which is a FSC many-body scar~\cite{4tv9-q7g7}. The probability for transition to a different state then becomes
\begin{align}
  P_{\theta = 0}(t) &= \frac{8 N}{U^2}  \sin^2\left( \frac{\delta Q}{2} \right) \sin^2\left( \frac{U t}{2} \right) \, .
\end{align}
For other values $\theta$, the perturbation $\hat{V}$ instead couples $|\psi \rangle$ directly to thermal states, and the relevant energy differences $E_n^{(0)} - E_\psi^{(0)}$ for non-zero $| \langle n^{(0)} | \hat{V} | \psi \rangle |^2$ become smaller as the system size $N$ increases.
Although perturbation theory breaks down for sufficiently large $N$, it can thus explain at least for small system why the many-body scars with $\theta = \pi$ decay significantly faster than those with $\theta = 0$. 
We note that the qualitative difference in the perturbation theory results for $\theta = 0$ and $\theta \neq 0$ also applies to states $|n\rangle$ in the many-body scar tower with fixed particle number that are defined below Eq.~\eqref{eq:nstate}.

\bibliography{refs}